%% file: main.tex
\documentclass[
aps,
prl,
reprint,
superscriptaddress,
amsfonts,
amssymb,
amsmath,
nofootinbib,
nobibnotes
]{revtex4-2}

\usepackage{graphicx}
\graphicspath{{figures/}{./}}
\usepackage{amsmath}
\usepackage{amsfonts}
\usepackage{amssymb}
\usepackage{xcolor}
\usepackage{xspace}
\usepackage[colorlinks=true, allcolors=blue]{hyperref}
\usepackage[capitalise]{cleveref}
\newcounter{theorysectionref}
\crefformat{theorysectionref}{#2\textit{Theory}#3}
\usepackage{threeparttable}
\usepackage{multirow}
\usepackage{enumerate}
\usepackage{subfig}
\usepackage{textgreek}
\usepackage{float}
\usepackage{threeparttable}
\usepackage{booktabs}

\begin{document}

\input{chap00_titlepage}

\input{chap01_introduction}

\input{chap02_theory}

\input{chap03_detector}

\input{chap04_sensitivity}

\input{chap05_summary}

\input{chap06_acknowledgments}

\bibliographystyle{apsrev4-2}
\bibliography{bib}

\input{chap07_end}

\end{document}

%% file: chap00_titlepage.tex
% !TeX root = ./main.tex

\title{Probing Charged Lepton Flavor Violating Interactions via $\mu^+\to e^+\gamma\gamma$ and $\mathrm{M}\to\gamma\gamma$}
\author{Siyuan~Chen}
\thanks{These authors contributed equally to this work.}
\affiliation{School of Physics, Sun Yat-sen University, Guangzhou 510275, China}
\affiliation{Platform for Muon Science and Technology, Sun Yat-sen University, Guangzhou 510275, China}
\author{Shihan~Zhao}
\thanks{These authors contributed equally to this work.}
\affiliation{School of Physics, Sun Yat-sen University, Guangzhou 510275, China}
\affiliation{Platform for Muon Science and Technology, Sun Yat-sen University, Guangzhou 510275, China}
\author{Yinyuan~Huang}
\affiliation{School of Physics, Sun Yat-sen University, Guangzhou 510275, China}
\affiliation{Platform for Muon Science and Technology, Sun Yat-sen University, Guangzhou 510275, China}
\author{Hao~Jiang}
\affiliation{School of Physics, Sun Yat-sen University, Guangzhou 510275, China}
\affiliation{Platform for Muon Science and Technology, Sun Yat-sen University, Guangzhou 510275, China}
\author{Guihao~Lu}
\affiliation{School of Physics, Sun Yat-sen University, Guangzhou 510275, China}
\affiliation{Platform for Muon Science and Technology, Sun Yat-sen University, Guangzhou 510275, China}
\author{Zhichao~Wang}
\affiliation{School of Physics, Sun Yat-sen University, Guangzhou 510275, China}
\affiliation{Platform for Muon Science and Technology, Sun Yat-sen University, Guangzhou 510275, China}
\author{Jian~Zhang}
\email[Corresponding author, ]{zhangjianphy@nankai.edu.cn}
\affiliation{School of Physics, Shangqiu Normal University, Shangqiu 476000, China}
\author{Jian~Tang}
\email[Corresponding author, ]{tangjian5@mail.sysu.edu.cn}
\affiliation{School of Physics, Sun Yat-sen University, Guangzhou 510275, China}
\affiliation{Platform for Muon Science and Technology, Sun Yat-sen University, Guangzhou 510275, China}

\date{\today}

\begin{abstract}
    The neutrinoless diphoton decay $\mu^+\to e^+\gamma\gamma$ and muonium annihilation $\mathrm{M}\to\gamma\gamma$ probe charged lepton flavor violation involving two photons. We present the detector concept and expected sensitivity of the proposed experiment. Based on Geant4 simulations, McMule background calculations, and profile likelihood analyses, one year of data taking at a muon rate of $10^7~\mu^+/\mathrm{s}$ would reach expected upper limits of $9.4\times10^{-14}$ on $\mathcal{B}(\mu^+\to e^+\gamma\gamma)$ and $7.3\times10^{-13}$ on $\mathcal{B}(\mathrm{M}\to\gamma\gamma)$ at $90\%$ confidence level. This experiment would improve the Crystal Box limit on $\mathcal{B}(\mu^+\to e^+\gamma\gamma)$ by nearly three orders of magnitude and conduct the first dedicated search for $\mathrm{M}\to\gamma\gamma$.
    Such direct searches do not rely on the loop-level relation to $\mu^+\to e^+\gamma$.
    %Moreover, since $\mathrm{M}\to\gamma\gamma$ is strongly suppressed for local dimension-7 Rayleigh operators, this channel can serve as an exploratory search for deviations from this framework.
    Moreover, since $\mathrm{M}\to\gamma\gamma$ is strongly suppressed for local dimension-7 Rayleigh operators, any observed signal would point to physics beyond this framework.
\end{abstract}

\maketitle

%% file: chap01_introduction.tex
% !TeX root = ./main.tex

\textit{\textbf{Introduction.}} ---
The discovery of neutrino oscillations established that neutrinos are massive and that lepton flavor mixing occurs in the neutral lepton sector~\cite{Kajita:2016cak,McDonald:2016ixn}. In the Standard Model minimally extended to accommodate light neutrino masses, however, charged lepton flavor violation (cLFV) is extraordinarily suppressed, with $\mathcal{B}(\mu^+\to e^+\gamma)$ expected at the level of $\mathcal{O}(10^{-54})$~\cite{Calibbi:2017uvl}. Any observation of cLFV would therefore provide unambiguous evidence for physics beyond this minimal extension. Muon experiments provide particularly stringent tests through searches for $\mu^+\to e^+\gamma$ at MEG/MEG~II~\cite{MEG:2013oxv,MEGII:2025gzr}, $\mu^+\to e^+e^-e^+$ at Mu3e~\cite{Mu3e:2020gyw}, and coherent $\mu^-\!-\!e^-$ conversion in nuclei at Mu2e~\cite{Mu2e:2014fns} and COMET~\cite{COMET:2018auw}.

These channels probe complementary interactions in the low-energy effective field theory (EFT). After electroweak symmetry breaking, $\mu^+\to e^+\gamma$ is generated at leading order by dimension-5 electromagnetic dipole operators, $\mathcal{O}\sim\bar{e}\sigma^{\mu\nu}\mu F_{\mu\nu}$. The $\mu^-\!-\!e^-$ conversion is dominated at leading order by dimension-6 $\mu eqq$ four-fermion operators, with dipole contributions suppressed by loop factors and nuclear overlap integrals~\cite{Kitano:2002mt,Cirigliano:2009bz}, while $\mu^+\to e^+e^-e^+$ receives model-dependent contributions from both classes of operators~\cite{Kuno:1999jp,Heeck:2016xwg}. The diphoton processes $\mu^+\to e^+\gamma\gamma$ and $\mathrm{M}\to\gamma\gamma$, where $\mathrm{M}$ denotes the $\mu^+e^-$ bound state muonium, provide access to additional structures. Besides dipole contributions accompanied by QED photon emission, they directly probe local dimension-7 diphoton (Rayleigh) operators containing a flavor-changing lepton bilinear and two electromagnetic field strength tensors~\cite{Fortuna:2022sxt,Fortuna:2023paj}.

The cLFV decays $\mu^+\to e^+\gamma$ and $\mu^+\to e^+\gamma\gamma$ are not independent within an EFT dominated by dimension-7 operators: the same Rayleigh operators that generate the latter channel also induce the former channel at the loop level. Applying the MEG~II branching ratio based on the 2021--2022 dataset, $\mathcal{B}(\mu^+\to e^+\gamma)<1.5\times10^{-13}$ at $90\%$ confidence level (C.L.)~\cite{MEGII:2025gzr}, to Eq.~(10) of Ref.~\cite{Fortuna:2022sxt} yields
\begin{equation}
    \mathcal{B}(\mu^+\to e^+\gamma\gamma)<2.3\times10^{-14}
    \quad (90\%\ \mathrm{C.L.}),
    \label{eq:indirectbound}
\end{equation}
for a benchmark with negligible dimension-5 dipole operators and cutoff scale $\Lambda=100~\mathrm{GeV}$. However, it is a benchmark-dependent consistency condition rather than a universal EFT bound: it relies on specific conditions, such as the absence of interference terms, and a common diphoton operator origin of the channel $\mu^+\to e^+\gamma$. Independent dipole Wilson coefficients can contribute directly to $\mu^+\to e^+\gamma$ and interfere with the loop-induced amplitude, which weakens or invalidates the numerical correlation. A diphoton signal above this benchmark while $\mu^+\to e^+\gamma$ remains unobserved would therefore require additional operator contributions, interference, or non-minimal matching conditions. Direct diphoton measurements can test these possibilities independently of the loop-level relation and provide additional information through photon energy and angular distributions.

The neutrinoless diphoton decay and muonium annihilation play distinct roles in this program. For the local dimension-7 interactions, $\mu^+\to e^+\gamma\gamma$ primarily constrains sums of squared chiral coefficients, whereas the annihilation of $S$-wave muonium in the ground state depends on chiral-difference combinations. The same operator structure implies a strong suppression of the muonium rate. Thus, despite their sensitivity to different chiral combinations, present muonium searches are not expected to compete with free-muon diphoton decay as measurements of the minimal dimension-7 Wilson coefficients.
%Instead, $\mathrm{M}\to\gamma\gamma$ constitutes an exploratory search for deviations from the above relation: an observable muonium signal without a corresponding free-muon diphoton signal would be incompatible with the contact-interaction framework.
Instead, $\mathrm{M}\to\gamma\gamma$ serves as a null test of the contact-interaction framework. A muonium signal without a corresponding free-muon diphoton signal would be incompatible with this framework.
These channels have attracted theoretical interest~\cite{Dreitlein_1962,Eeg:2000eg,Eeg:2001cca,MEG:2020zxk,Conlin:2022sga,Fortuna:2022sxt,Fortuna:2023paj,Hostert:2023gpk,Uesaka:2024tfn,Chang:2024xvc,Greljo:2025ljr}, but their experimental exploration has received little attention until now.
In a related earlier study in 1959, York \textit{et al.} searched for $\mu^+e^-\to\gamma\gamma$ annihilation using positive muons stopped in a Cu target~\cite{PhysRevLett.3.288}. This search set only a loose bound on the diphoton process due to the limited precision. In 1988, the Crystal Box experiment set the strongest direct limit on $\mu^+\to e^+\gamma\gamma$, $\mathcal{B}(\mu^+\to e^+\gamma\gamma)<7.2\times10^{-11}$ at 90\% C.L.~\cite{Grosnick:1986pr,Bolton:1988af}. No direct search for either diphoton process has been reported since then.

New searches are particularly timely in China, where dedicated accelerator muon sources have yet to be commissioned~\cite{Hong:2024gnp,Cai:2023caf,Xu:2025spd,Liu:2025ejy,An:2025lws}.
In particular, high-intensity muon beams at the China initiative Accelerator Driven System (CiADS) are expected to reach world-leading levels.
The MACE Phase-I experiment, a pilot stage of the Muonium-to-Antimuonium Conversion Experiment (MACE)~\cite{Bai:2024skk,Zhao:2024qjb,Chen:2024jmg,Lu:2025col,Lu:2026xrn}, aims to fill the gap for both diphoton processes. Before construction of the full MACE detector, Phase-I is designed to validate key detector technologies and operate at an intense $\mu^+$ beamline. Its detector concept combines a pure cesium iodide electromagnetic calorimeter (ECAL), a scintillating fiber tracker (SciFi), and a tiled timing counter (TTC). The ECAL reconstructs photon energies, positions, and arrival times, while the SciFi tracker and TTC identify charged particles and provide tracking and timing information for background suppression.

This Letter presents the detector concept and sensitivity estimation of MACE Phase-I to $\mu^+\to e^+\gamma\gamma$ and $\mathrm{M}\to\gamma\gamma$. For free muon decay, the expected sensitivity is nearly three orders of magnitude below the Crystal Box limit and approaches the indirect benchmark. For muonium annihilation, MACE Phase-I would perform the first dedicated search. More broadly, the detector would allow a direct search for an exotic particle $X$ in $\mu^+\to e^+X$ followed by $X\to\gamma\gamma$~\cite{Bauer:2019gfk,Cornella:2019uxs}, which is left for future work.

%% file: chap02_theory.tex
% !TeX root = ./main.tex

\textit{\textbf{Theory.}} ---
\refstepcounter{theorysectionref}
\label{sec:theory}
In the low-energy EFT, both $\mu^+\to e^+\gamma\gamma$ and $\mathrm{M}\to\gamma\gamma$ can receive contributions from cLFV effective operators coupling the $\mu$--$e$ transition to two photons. To isolate the specific diphoton contributions discussed in the Introduction, the quantitative analysis is restricted to the dimension-7 ``Rayleigh'' operators, namely the local contact interactions described by~\cite{Fortuna:2022sxt,Bowman:1978kz}
\begin{align}
    \mathcal{L}_{\mathrm{eff}} & = - \frac{1}{\Lambda^3}
    \left[
        \left(
        G_{SL}^{\mu e}\bar{\mu}P_L e
        + G_{SR}^{\mu e}\bar{\mu}P_R e
        \right)F_{\alpha\beta}F^{\alpha\beta}
        \right. \nonumber                                    \\
        & \left.
        + \left(
        \tilde{G}_{SL}^{\mu e}\bar{\mu}P_L e
        + \tilde{G}_{SR}^{\mu e}\bar{\mu}P_R e
        \right)\tilde{F}_{\alpha\beta}F^{\alpha\beta}
        + \mathrm{h.c.}
        \right].
\end{align}
Here $\Lambda$ is the new physics scale, and $G_{S(L,R)}^{\mu e}$ and $\tilde G_{S(L,R)}^{\mu e}$ are dimensionless complex Wilson coefficients. The electromagnetic field strength tensor is denoted by $F^{\alpha\beta}$, and its dual is $\tilde F^{\alpha\beta}=\frac{1}{2}\varepsilon^{\alpha\beta\rho\sigma}F_{\rho\sigma}$.

With $m_e=0$, the double differential decay width of $\mu^+\to e^+\gamma\gamma$ with respect to the photon energies $E_{\gamma_1}$ and $E_{\gamma_2}$ is given by~\cite{Fortuna:2022sxt}
\begin{equation}
    \frac{\mathrm{d}^{2}\Gamma}
    {\mathrm{d}E_{\gamma_1}\mathrm{d}E_{\gamma_2}}
    =
    \frac{|G_{\mu e}^{\mathrm{inc}}|^2}{4\pi^3\Lambda^6}
    E_eE_{\gamma_1}^{2}E_{\gamma_2}^{2}
    (1-\cos\theta_\gamma)^2,
    \label{eq:muegg-differential}
\end{equation}
where
\begin{equation}
    |G_{\mu e}^{\mathrm{inc}}|^2
    =|G_{SR}^{\mu e}|^2+|G_{SL}^{\mu e}|^2
    +|\tilde G_{SR}^{\mu e}|^2+|\tilde G_{SL}^{\mu e}|^2,
\end{equation}
$E_e=m_\mu-E_{\gamma_1}-E_{\gamma_2}$ is the positron energy, and $\theta_\gamma$ is the angle between the two photons, fixed by energy and momentum conservation.
The distribution in \cref{eq:muegg-differential} assumes dominance of the contact Rayleigh operators. If the dipole contribution dominates instead, the $\mu^+\to e^+\gamma\gamma$ spectrum will be enhanced at soft photon energies~\cite{Fortuna:2022sxt,Fortuna:2023paj}. Integrating \cref{eq:muegg-differential} over the full three-body phase space gives the total width~\cite{Fortuna:2022sxt}
\begin{equation}
    \Gamma(\mu^+\to e^+\gamma\gamma)
    =\frac{|G_{\mu e}^{\mathrm{inc}}|^2m_\mu^7}
    {3840\pi^3\Lambda^6}.
    \label{eq:muegg-total}
\end{equation}
With $\Gamma_\mu^{\mathrm{tot}}\simeq\Gamma(\mu^+\to e^+\nu_e\bar{\nu}_\mu)$ for the total muon decay width, the branching ratio is $\mathcal{B}(\mu^+\to e^+\gamma\gamma)\simeq(12.7~\mathrm{GeV}/\Lambda)^6|G_{\mu e}^{\mathrm{inc}}|^2$. For illustration, taking $|G_{\mu e}^{\mathrm{inc}}|=1$ and $\Lambda=1000~\mathrm{GeV}$ gives $\mathcal{B}(\mu^+\to e^+\gamma\gamma)=4.2\times10^{-12}$.
This benchmark lies below the Crystal Box limit~\cite{Bolton:1988af}, while potentially being accessible to MACE Phase-I.

%The diphoton annihilation of ground-state muonium proceeds only from the spin-singlet state, para-muonium. Charge-conjugation invariance forbids the decay of the spin-triplet state, ortho-muonium ($C=-1$), into two photons ($C=+1$). One quarter of the muonium formed in the target is para-muonium.
Charge-conjugation invariance restricts $\mathrm{M}\to\gamma\gamma$ to the spin-singlet state, para-muonium ($\mathrm{M}^{\mathrm{P}}$), which constitutes one quarter of the muonium formed in the target.
The effective diphoton annihilation rate is therefore $\Gamma(\mathrm{M}\to\gamma\gamma)=\Gamma(\mathrm{M}^{\mathrm{P}}\to\gamma\gamma)/4$, which gives
\begin{align}
    \Gamma(\mathrm{M}\to\gamma\gamma)
     & =\frac{f_{\mathrm{M}}^2 M_{\mathrm{M}}^5}{64\pi\Lambda^6}\,
    |G^{\mathrm{cdc}}_{\mu e}|^2
    \approx\frac{\alpha^3 m_e^3 m_\mu^4}{16\pi^2\Lambda^6}\,
    |G^{\mathrm{cdc}}_{\mu e}|^2,
    \label{eq:mgammagamma}
\end{align}
where the chiral-difference coefficient combination is
\begin{equation}
    |G_{\mu e}^{\mathrm{cdc}}|^2
    =|G_{SR}^{\mu e}-G_{SL}^{\mu e}|^2
    +|\tilde G_{SR}^{\mu e}-\tilde G_{SL}^{\mu e}|^2.
\end{equation}
With relativistic normalization, the para-muonium decay constant is defined as $f_{\mathrm M}=2|\varphi(0)|/\sqrt{M_{\mathrm M}}$~\cite{Conlin:2020veq}, where $|\varphi(0)|^2=(m_r\alpha)^3/\pi$ is the squared modulus of the $S$-wave function at the origin, $m_r=m_em_\mu/(m_e+m_\mu)\simeq m_e$ is the reduced mass, $\alpha$ is the fine-structure constant, and $M_{\mathrm M}\simeq m_\mu+m_e$ is the muonium mass. For muonium at rest, the two photons are emitted back to back with energies $E_\gamma\simeq M_{\mathrm M}/2\simeq53.1~\mathrm{MeV}$.

The two channels depend on different combinations of the underlying cLFV coefficients: $\mu^+\to e^+\gamma\gamma$ depends on the incoherent sum $|G_{\mu e}^{\mathrm{inc}}|^2$, whereas $\mathrm{M}\to\gamma\gamma$ depends on the chiral-difference combination $|G_{\mu e}^{\mathrm{cdc}}|^2$. Since the total decay widths of muonium and the muon are nearly equal, $\Gamma_{\mathrm{M}}^{\mathrm{tot}}\simeq\Gamma_\mu^{\mathrm{tot}}$~\cite{Czarnecki:1999yj}, the ratio of the branching ratios equals the ratio of the two widths,
\begin{align}
    \frac{\mathcal{B}(\mathrm{M}\to\gamma\gamma)}
    {\mathcal{B}(\mu^+\to e^+\gamma\gamma)}
    \lesssim 480\pi\alpha^3\frac{m_e^3}{m_\mu^3}
    \approx 6.6 \times10^{-11}.
    \label{eq:gammasratio}
\end{align}
Here the inequality $|G_{\mu e}^{\mathrm{cdc}}|^2\leq2|G_{\mu e}^{\mathrm{inc}}|^2$ following from $|a-b|^2\le2(|a|^2+|b|^2)$ is used.
%Within the local dimension-7 framework, \cref{eq:gammasratio} predicts far fewer than one $\mathrm{M}\to\gamma\gamma$ event. The channel is therefore a null test of this framework. Any observed signal would require additional contributions. Examples are a light flavor-violating axion-like particle (ALP)~\cite{Greljo:2025ljr,Cornella:2019uxs} and operator structures that act differently on the bound state and on the free decay~\cite{Fortuna:2022sxt,Fortuna:2023paj,Bowman:1978kz}.
Within the local dimension-7 framework, \cref{eq:gammasratio} predicts far fewer than one $\mathrm{M}\to\gamma\gamma$ event even for $\mathcal{B}(\mu^+ \to e^+ \gamma \gamma)$ at the edge of the Phase-I reach. The channel is thus a null test of the contact-interaction description: any observed signal would exceed its prediction by many orders of magnitude. One example is a light axion-like particle (ALP) $a$ with flavor-violating couplings~\cite{Greljo:2025ljr,Cornella:2019uxs}. For $m_\mu-m_e<m_a<M_{\mathrm{M}}$, $a$ can mediate $\mathrm{M}\to\gamma\gamma$, while $\mu^+\to e^+a$ is kinematically forbidden. Operator structures beyond the Rayleigh set also project onto the spin-singlet bound state differently than onto the free decay~\cite{Fortuna:2022sxt,Fortuna:2023paj,Bowman:1978kz}. $\mathrm{M}\to\gamma\gamma$ therefore provides a clean probe of physics beyond the contact interactions.

%% file: chap03_detector.tex
% !TeX root = ./main.tex

\textit{\textbf{Detector concept.}} ---
The detector requirements follow from the signal and background signatures of the two channels. For the three-body decay $\mu^+\to e^+\gamma\gamma$ at rest, the absence of neutrinos ensures that the total visible energy satisfies $E_{\mathrm{vis}} \equiv E_e + E_{\gamma_1} + E_{\gamma_2} = m_\mu$, and the final state is coplanar. The signal therefore forms a peak at the kinematic endpoint, smeared only by detector resolution and radiative effects. In contrast, the leading Standard Model background from double radiative decay, $\mu^+\to e^+\nu_e\bar{\nu}_\mu\gamma\gamma$, produces a continuous spectrum below $m_\mu$ because the neutrinos carry away energy; its contribution is evaluated with \textsc{McMule}~\cite{Banerjee:2020rww}. For muonium annihilation at rest, $\mathrm{M}\to\gamma\gamma$, the signal produces two back-to-back photons of equal energy ($E_\gamma \approx 53$~MeV), with the reconstructed total energy peaking at $E_{\mathrm{vis}} \approx 106.17$~MeV. The dominant background arises from accidental pileup of two Michel positrons misidentified as photons, and is smeared into the signal peak by detector resolution. Both channels therefore require precise energy measurements of photons and positrons, identification of charged particles, and fast timing.

\begin{figure}[!t]
    \centering
    \includegraphics[width=0.7\columnwidth]{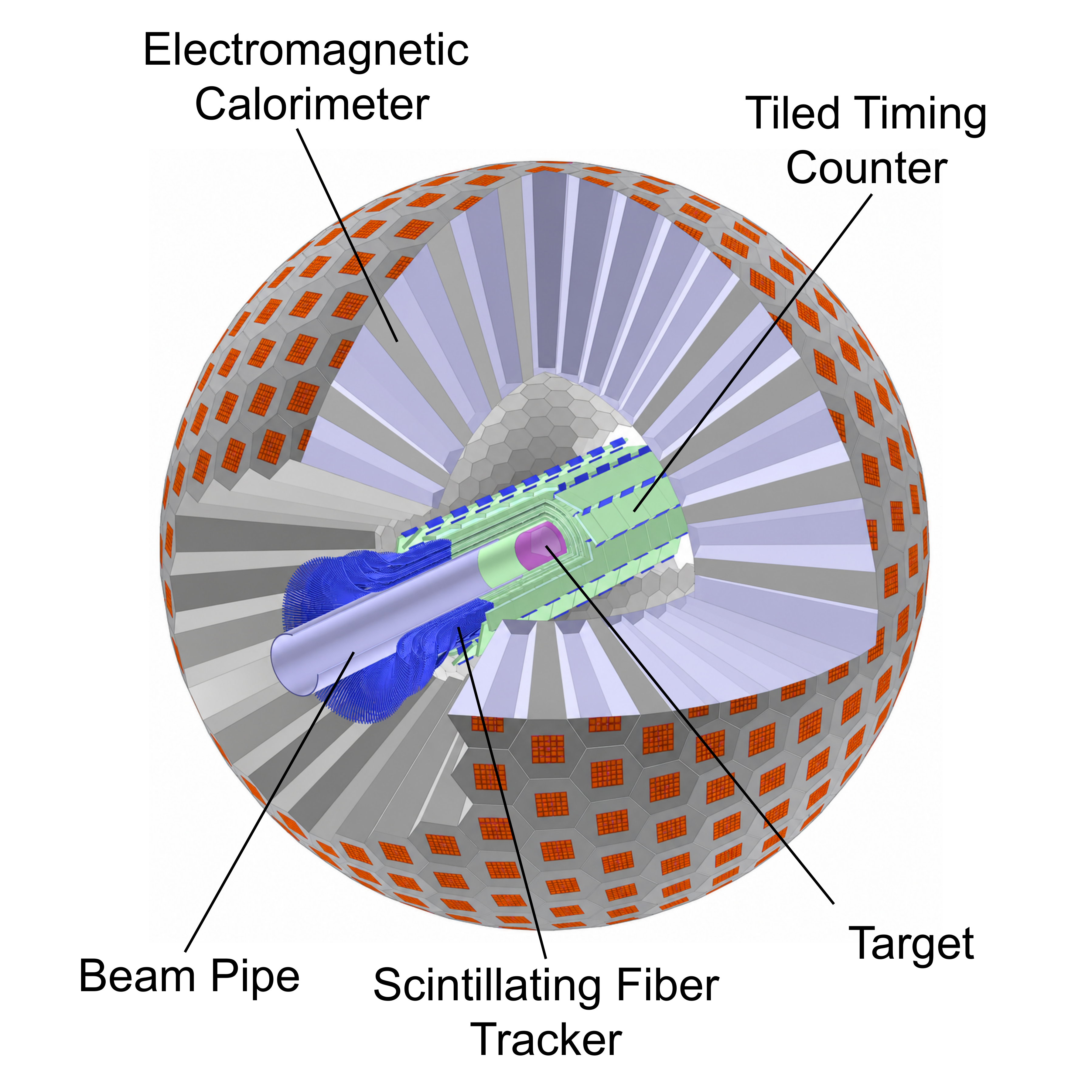}
    \caption{Schematic view of the MACE Phase-I detector, consisting of a scintillating fiber (SciFi) tracker, a tiled timing counter (TTC), and a CsI electromagnetic calorimeter (ECAL) surrounding the stopping target for charged particle tracking, timing, and photon reconstruction.}
    \label{fig:schematic}
\end{figure}

As shown in \cref{fig:schematic},
the MACE Phase-I detector consists of a scintillating fiber tracker (SciFi), a tiled timing counter (TTC), and a pure cesium iodide (CsI) electromagnetic calorimeter (ECAL) around the stopping target.
The SciFi tracker and TTC provide charged particle tracking, identification, and fast timing for background suppression. The ECAL reconstructs the energy, direction, and arrival time of photons in the tens of MeV range.
The Phase-I detector employs different stopping targets for the two cLFV channels. A Mylar target is used for the $\mu^+\to e^+\gamma\gamma$ search. For muonium production, a silica-aerogel target is used to stop the incident muons and form muonium (see End Matter). The muonium formation efficiency is set to 50\%, a value typically achieved in previous studies~\cite{Zhao:2023plv,Chen:2026tdg}.
The event geometrical acceptances are $70\%$ for $\mu^+\to e^+\gamma\gamma$ and $87\%$ for $\mathrm{M}\to\gamma\gamma$. Full \textsc{Geant4} simulations~\cite{GEANT4:2002zbu} give identification efficiencies of $99.995\%$ per positron and $94.6\%$ per photon.

%% file: chap04_sensitivity.tex
% !TeX root = ./main.tex

\begin{figure*}[!t]
    \centering
    \subfloat[$\mu^+\to e^+\gamma\gamma$]{%
        \includegraphics[width=0.45\textwidth]{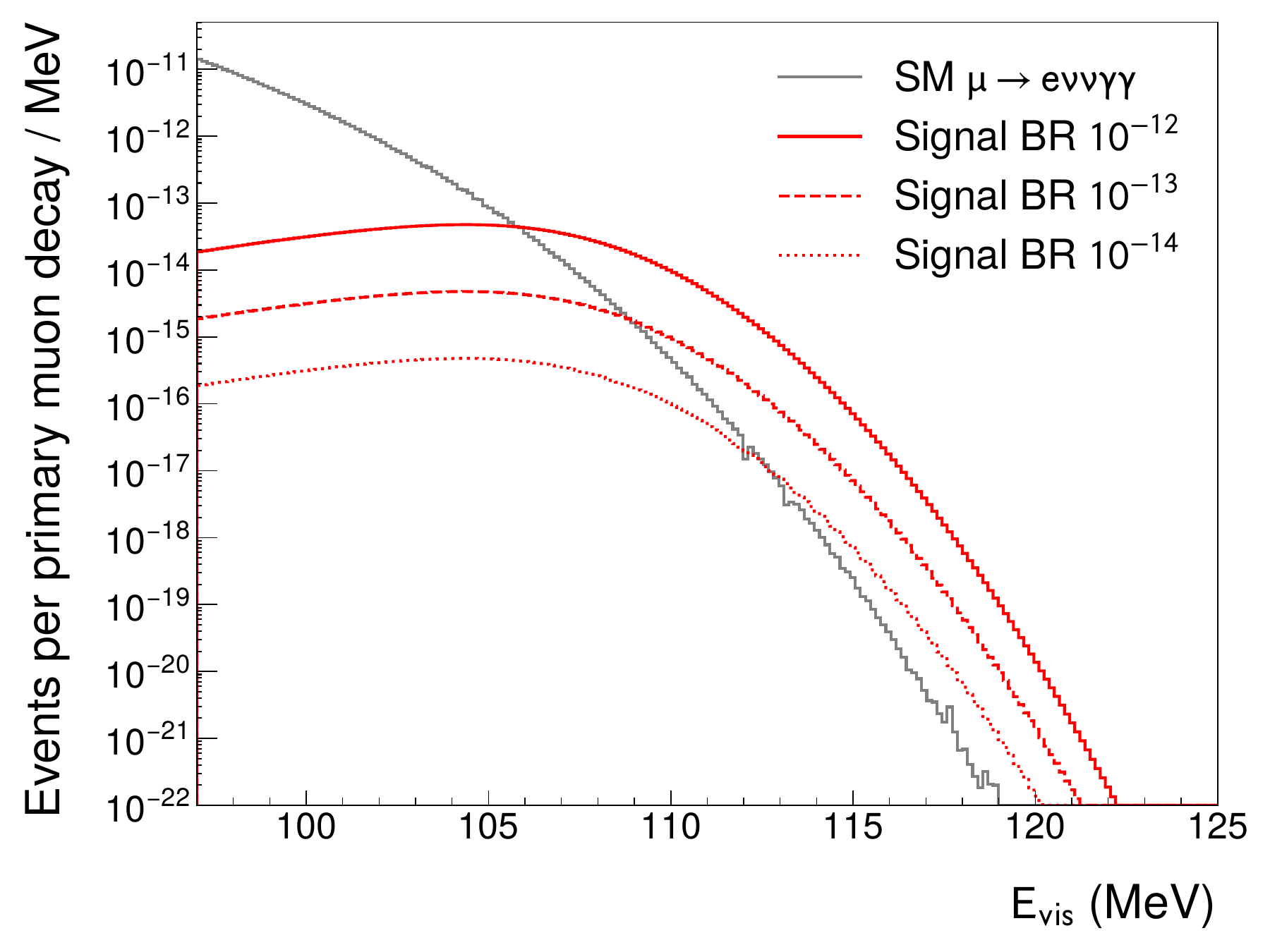}%
        \label{fig:megg-spectrum}%
    }\hfill
    \subfloat[$\mathrm{M}\to\gamma\gamma$]{%
        \includegraphics[width=0.45\textwidth]{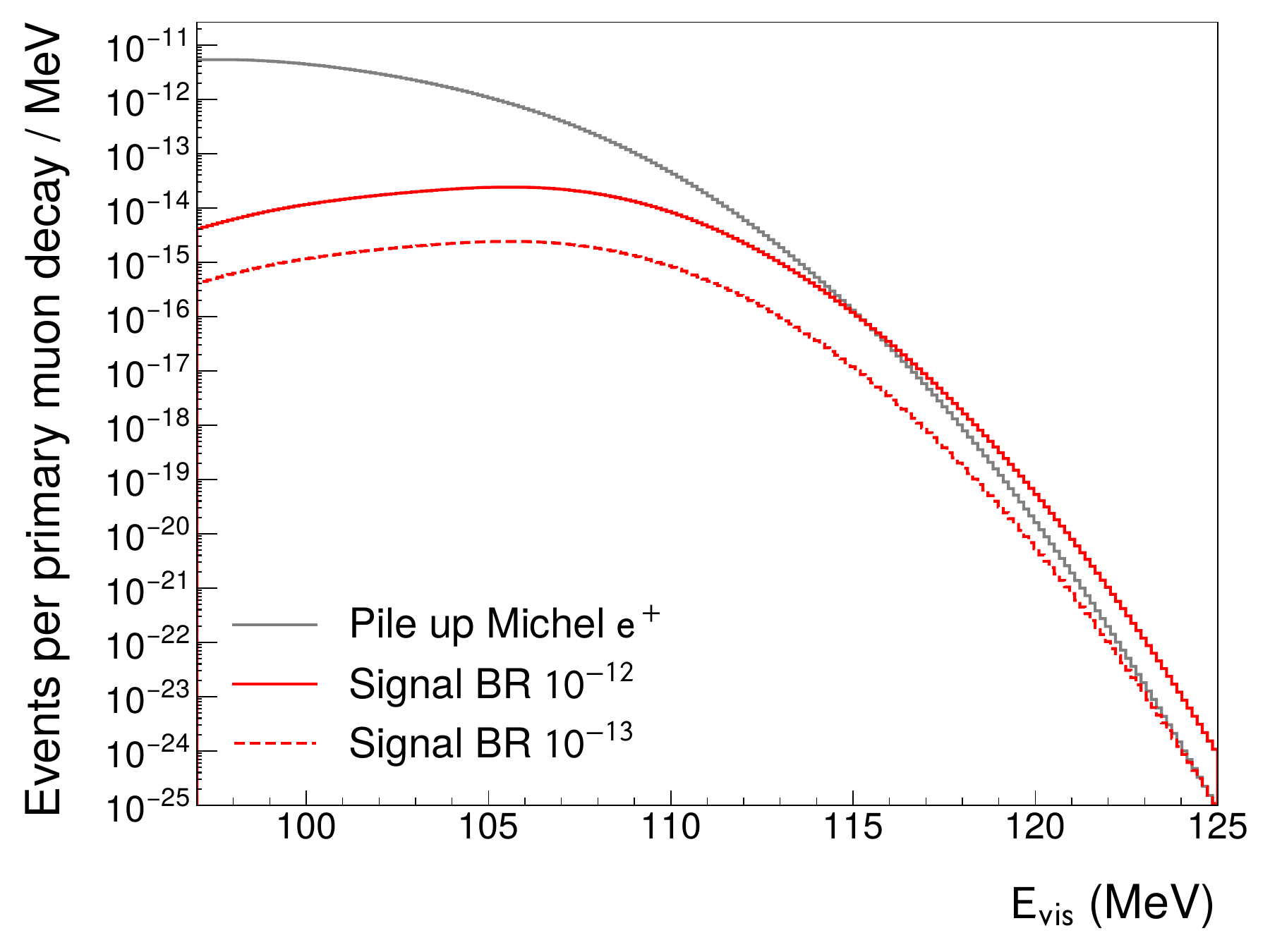}%
        \label{fig:mgg-spectrum}%
    }
    \caption{Reconstructed energy distributions per primary muon decay with the $15\,X_0$ ECAL for (a) $\mu^+\to e^+\gamma\gamma$ signals with branching ratio (BR) $\mathcal{B}=10^{-12}$, $10^{-13}$, and $10^{-14}$, and the Standard Model backgrounds, and (b) $\mathrm{M}\to\gamma\gamma$ signals with $\mathcal{B}=10^{-12}$ and $10^{-13}$, and the accidental backgrounds taken into account.}
    \label{fig:spectra}
\end{figure*}
\textit{\textbf{Sensitivity estimation.}} ---
The expected upper limits are evaluated for ECAL lengths of $8\,X_0$, $10\,X_0$, and $15\,X_0$ and an exposure of one year of data taking at $10^7~\mu^+/\mathrm{s}$, corresponding to $3.2\times10^{14}$ primary muons. Both analyses use 200 bins in total visible energy over $97<E_{\mathrm{vis}}<125~\mathrm{MeV}$.
For $15\,X_0$, the total relative ECAL energy resolution at $53~\mathrm{MeV}$, including a nonlinearity term, is approximately $3.6\%$ for both photons and positrons (see End Matter).

For $\mu^+\to e^+\gamma\gamma$, the simulated detector responses are applied to the \textsc{Geant4} signal events and incorporated directly into the \textsc{McMule} integration of the double radiative background. In the \textsc{McMule} calculation, each photon energy is required to exceed $1~\mathrm{MeV}$ and the total neutrino energy to be below $30~\mathrm{MeV}$.
A simulated reconstruction efficiency of $90\%$ for the single positron track is applied once to each signal and background event. The total signal efficiency for $15\,X_0$ is $44.69\%$.

For $\mathrm{M}\to\gamma\gamma$, the signal spectrum is obtained by convolving the responses of the two photons. For the accidental background, the single Michel positron spectrum is first smeared with the positron response, and two such spectra are convolved. Each signal photon or background positron must have a reconstructed energy above $45~\mathrm{MeV}$, and the two candidates must have an opening angle within $6.5^\circ$ of $180^\circ$. The total signal efficiency for $15\,X_0$ is $22.00\%$.
The accidental background is modeled as two Michel positrons from muon decays within $0.6~\mathrm{ns}$ of each other, with an opening angle within $6.5^\circ$ of $180^\circ$, that are both misidentified as photons. Its rate is calculated for Poisson-distributed decays at a constant rate, using the geometrical acceptance of this channel and an effective joint misidentification probability of $5.3\times10^{-5}$ per positron pair.

\begin{figure}[!t]
    \centering
    \includegraphics[width=0.9\columnwidth]{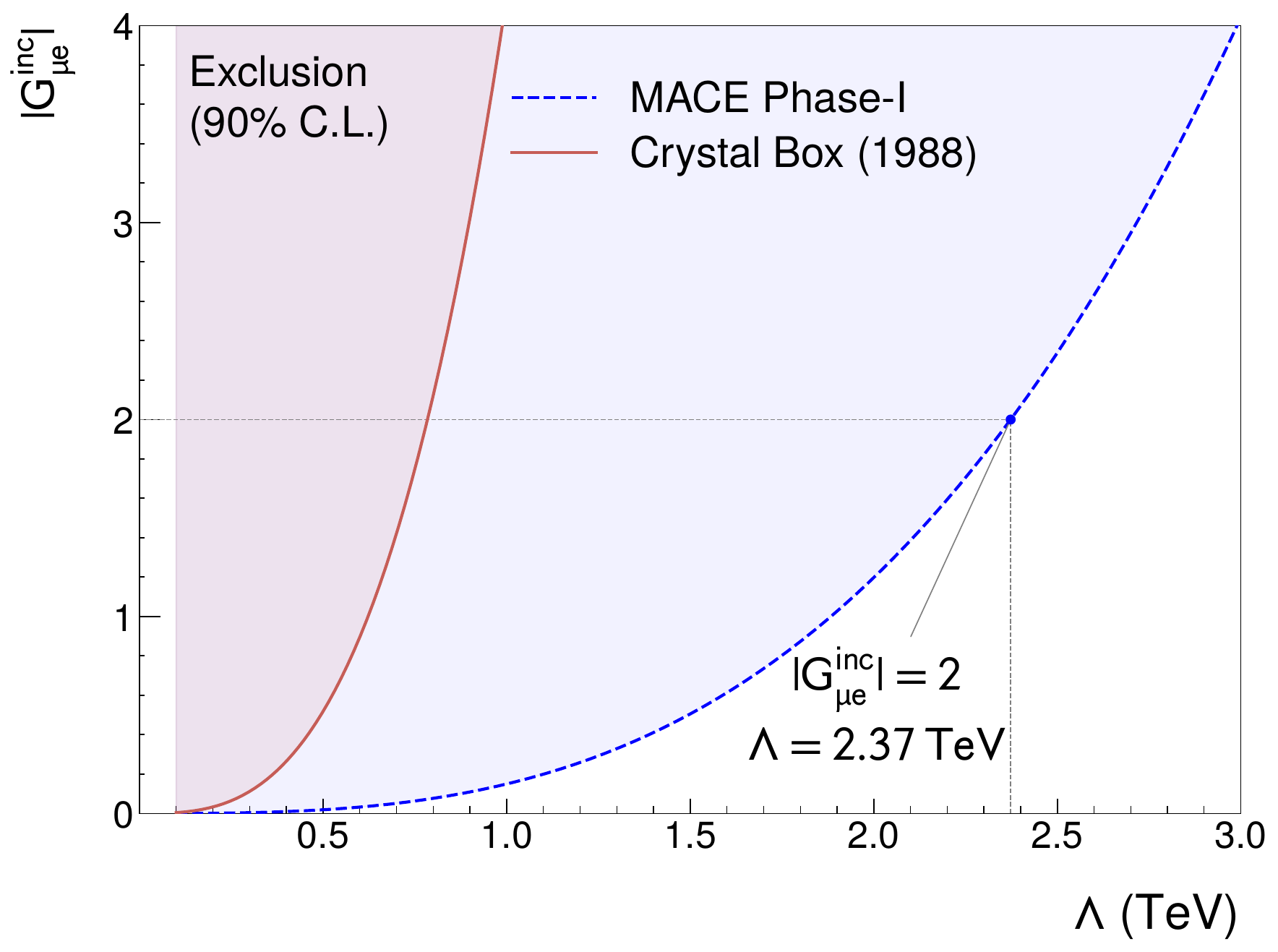}
    \caption{Expected 90\% C.L. exclusion from $\mu^+\to e^+\gamma\gamma$ for dimension-7 Rayleigh operators. The shaded region above each curve corresponds to excluded parameter values. The marked point has $|G_{\mu e}^{\mathrm{inc}}|=2$, when all four Wilson coefficients have unit magnitude.}
    \label{fig:lambda-cinc}
\end{figure}

The reconstructed spectra are shown in \cref{fig:megg-spectrum,fig:mgg-spectrum}. Expected 90\% C.L. upper limits are obtained from a binned profile likelihood using a background-only Asimov dataset~\cite{Cowan:2010js}. In each channel the background normalization in each energy bin has an independent Gaussian constraint with a relative width of $5\%$. As listed in \cref{tab:branching-ratio-limits}, the $15\,X_0$ configuration gives the strongest sensitivity for both channels.
With \cref{eq:muegg-total}, the $15\,X_0$ limit on $\mathcal{B}(\mu^+\to e^+\gamma\gamma)$ is translated into the expected exclusion in the $(\Lambda,|G_{\mu e}^{\mathrm{inc}}|)$ plane shown in \cref{fig:lambda-cinc}. At $|G_{\mu e}^{\mathrm{inc}}|=2$, the expected lower limit on $\Lambda$ is $2.37~\mathrm{TeV}$, compared with $0.78~\mathrm{TeV}$ from the Crystal Box limit~\cite{Bolton:1988af}.

%% file: chap05_summary.tex
% !TeX root = ./main.tex

\textit{\textbf{Summary.}} ---
No direct search for $\mu^+\to e^+\gamma\gamma$ or $\mathrm{M}\to\gamma\gamma$ has been reported since the Crystal Box experiment. This Letter presents the detector concept and expected sensitivity of MACE Phase-I to these two diphoton cLFV channels. With a sufficient configuration of the detector system ($15\,X_0$ ECAL), one year of data taking at $10^7~\mu^+/\mathrm{s}$ would reach expected 90\% C.L. upper limits of $9.4\times10^{-14}$ on $\mathcal{B}(\mu^+\to e^+\gamma\gamma)$ and $7.3\times10^{-13}$ on $\mathcal{B}(\mathrm{M}\to\gamma\gamma)$. The sensitivity of $\mu^+\to e^+\gamma\gamma$ is nearly three orders of magnitude better than the latest limit of the Crystal Box experiment, and lies within a factor of about four of the indirect benchmark derived from the MEG II bound on $\mu^+\to e^+\gamma$. This search directly constrains the dimension-7 Rayleigh operators. It can, therefore, test scenarios with additional dipole contributions, interference, or non-minimal matching conditions. For $\mathrm{M}\to\gamma\gamma$, MACE Phase-I would perform the first dedicated search.
Within the local dimension-7 framework, far fewer than one signal event is expected. Any observed signal would point to physics beyond this framework, such as an ALP inaccessible in free muon decay or different operator structures.
This study indicates that MACE Phase-I would have promising sensitivity to diphoton cLFV processes. It would not only extend existing muon cLFV searches, but also provide a reference for future high-intensity muon experiments. The same setup will further open the way to searches for new particles with muon beams.

%% file: chap06_acknowledgments.tex
% !TeX root = ./main.tex

\textit{\textbf{Acknowledgments.}} ---
The authors would like to acknowledge the MACE Working Group for their invaluable discussions. This work was supported by the National Natural Science Foundation of China under Grant No. 12075326, Guangdong Basic and Applied Basic Research Foundation under Grant No. 2025A1515010669, the Natural Science Foundation of Guangzhou under Grant No. 2024A04J6243, and Fundamental Research Funds for the Central Universities (23xkjc017) in Sun Yat-sen University. This research was partially supported by the Munich Institute for Astro-, Particle and BioPhysics (MIAPbP) which is funded by the Deutsche Forschungsgemeinschaft (DFG, German Research Foundation) under Germany's Excellence Strategy--EXC-2094--390783311. J.~T. is grateful to the Southern Center for Nuclear-Science Theory (SCNT) at the Institute of Modern Physics in the Chinese Academy of Sciences for hospitality. The simulation benefited greatly from the provision of computing resources by the National Supercomputer Center in Guangzhou.

%% file: chap07_end.tex
% !TeX root = ./main.tex

\section*{End Matter}

\begin{figure}[!t]
    \centering
    \includegraphics[width=\columnwidth]{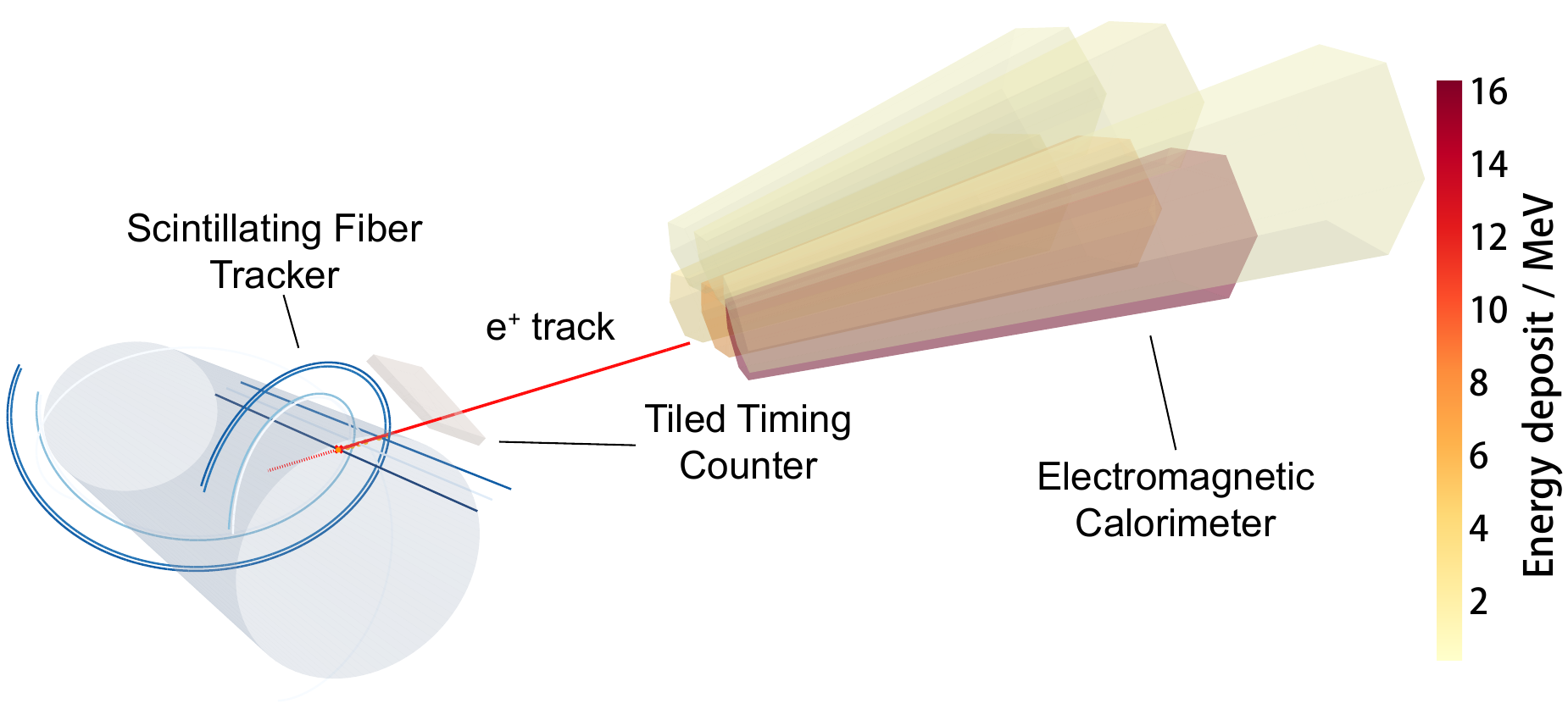}
    \caption{Simulated event display of a Michel positron in the MACE Phase-I detector. The positron track (red) crosses the SciFi tracker and a TTC tile before reaching the ECAL. Axial and helical fibers with hits are shown, and the color scale gives the energy deposited in each ECAL crystal.}
    \label{fig:phasei-event-display}
\end{figure}

\textit{Detector layout.} --- A simulated event display of a positron crossing the MACE Phase-I detector is shown in \cref{fig:phasei-event-display}. In the \textsc{Geant4} model, the stopping target is placed at the center of a vacuum beam pipe with an inner radius of 40~mm. For $\mu^+\to e^+\gamma\gamma$, the target is a 0.9~mm thick elliptical Mylar plate inclined at $45^\circ$ to the beam axis. Its projection along the beam is a disk of 30~mm radius. For $\mathrm{M}\to\gamma\gamma$, the target is a cylinder of silica aerogel with a radius of 30~mm and a length of 60~mm.

The SciFi tracker consists of 16 concentric cylindrical layers of scintillating fibers with 3904 readout channels. The layers are tightly stacked between radii of 45.0 and 65.0~mm. Within each layer, adjacent fibers touch without gaps. In axial layers, the fibers are parallel to the beam axis and measure the azimuthal angle $\phi$ at a known radius. In helical layers, each fiber rotates by $+360^\circ$ or $-360^\circ$ in $\phi$ over the active length, so that each $\phi$ along the fiber corresponds to a unique $z$. The 16 layers consist of two repetitions of the pattern [axial, axial, $+360^\circ$, $+360^\circ$, axial, axial, $-360^\circ$, $-360^\circ$], giving 8 axial and 8 helical layers. The $z$ coordinate of a hit is determined from the $\phi$ measured in the axial layers and the position of the helical fiber with a hit, which provides 3D tracking of charged particles.
The TTC consists of 108 plastic scintillator tiles of $52\times50\times5~\mathrm{mm}^3$. The tiles are arranged in 9 rings of 12 tiles at a radius of 85~mm and tilted by $17^\circ$, and each tile is read out by two SiPMs. The ECAL crystals are arranged as a Class I $\mathrm{GP}(8,0)$ Goldberg polyhedron~\cite{Goldberg1937}, consisting of 12 regular pentagonal and 556 irregular hexagonal modules that surround the stopping target with nearly full $4\pi$ coverage. These modules are categorized into ten types according to their geometry. The ECAL has an inner radius of 260~mm and beam openings with a radius of 104~mm upstream and downstream. The crystal length is 280~mm for $15\,X_0$, and shorter crystals are used for $8\,X_0$ and $10\,X_0$.

\begin{figure}[!t]
    \centering
    \includegraphics[width=0.9\columnwidth]{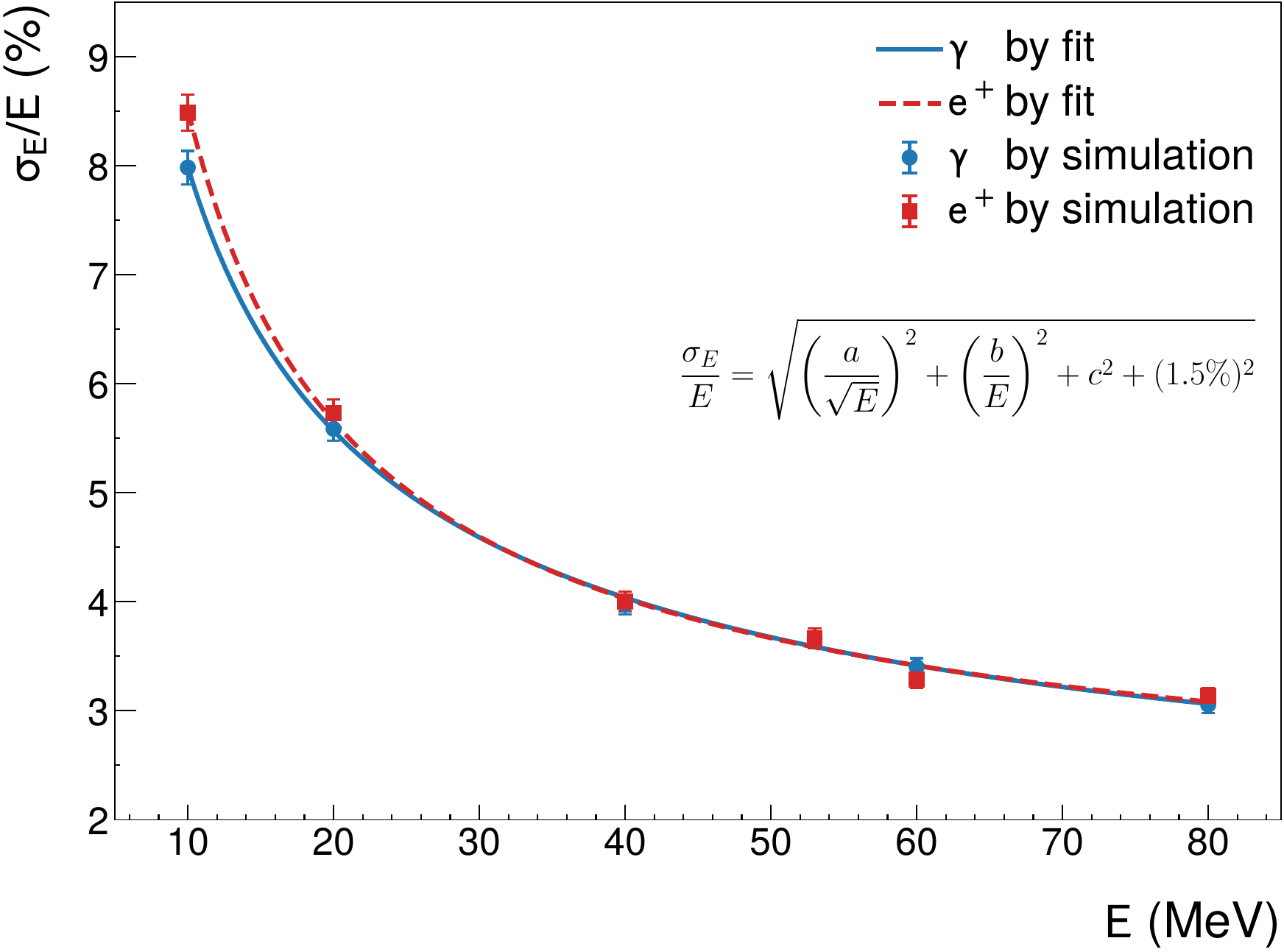}
    \caption{Energy resolution of the $15\,X_0$ ECAL for photons and positrons as a function of energy. The points are obtained from \textsc{Geant4} simulation and the curves show the fitted energy dependence. Both include the 1.5\% nonlinearity term.}
    \label{fig:ecal-resolution}
\end{figure}

\begin{figure}[!t]
    \centering
    \includegraphics[width=0.9\columnwidth]{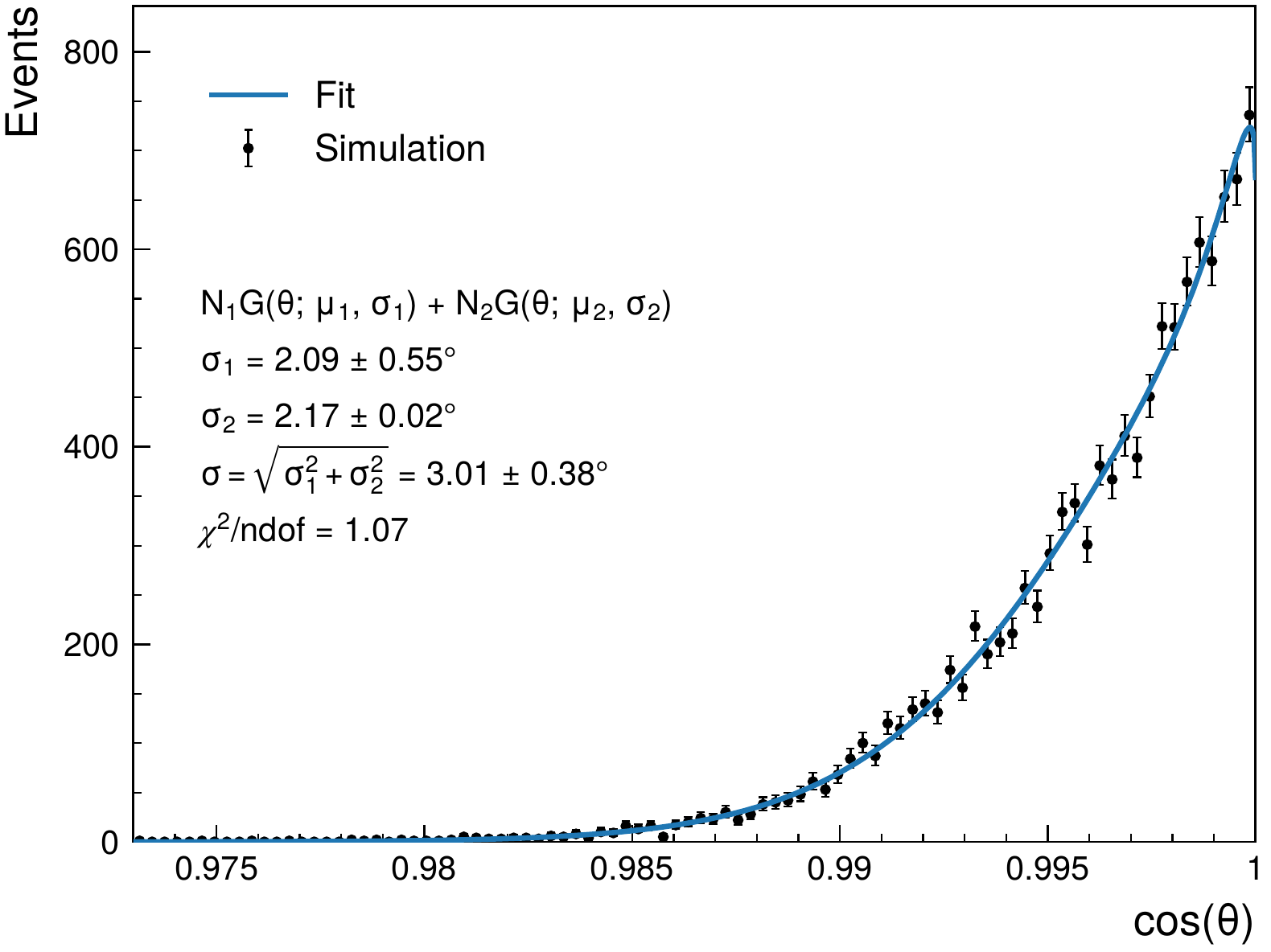}
    \caption{Distribution of $\cos\theta$ for 53~MeV photons in the $15\,X_0$ ECAL, where $\theta$ is the angle between the reconstructed and true photon directions. The points are obtained from \textsc{Geant4} simulation and the curve is a fit with a double Gaussian model in $\theta$.}
    \label{fig:ecal-angular-resolution}
\end{figure}

\textit{Detector response model.} --- The ECAL response is calibrated with full \textsc{Geant4} simulations of single photons and positrons at 10, 20, 40, 53, 60, and 80~MeV, separately for the $8\,X_0$, $10\,X_0$, and $15\,X_0$ crystals. The simulation includes optical photon transport in the crystals and the SiPM photon detection efficiency~\cite{Gola:2019idb}. Crystals with a deposited energy below 500~keV or fewer than 100 photoelectrons are excluded, and each crystal signal is smeared by a Gaussian with a width of 50 photoelectrons to account for electronics noise~\cite{Atanov:2023oge}. Photons and positrons are calibrated separately in two steps. First, the photoelectron signal is converted to deposited energy for each crystal type. Second, the summed signal of a cluster, formed by the seed crystal and its first and second neighbors, is corrected for energy leakage. The reconstructed spectrum at each energy is fitted with a Crystal Ball function~\cite{Gaiser:1982yw}, and the peak position and width are described as functions of energy. A relative nonlinearity of 1.5\% is added to the width in quadrature. The energy resolution for $15\,X_0$ is shown in \cref{fig:ecal-resolution}. At 53~MeV, it is 3.6\% for both photons and positrons. The ECAL angular resolution is studied with \textsc{Geant4} simulations of photons with the $\mathrm{M}\to\gamma\gamma$ signal energy, emitted isotropically from the target. The photon direction is reconstructed from the target center to the cluster position, which is the mean of the crystal centroids weighted by their deposited energies. The angular resolution of about $3^\circ$ is obtained from a fit to the distribution of $\cos\theta$, where $\theta$ is the angle between the reconstructed and true photon directions (as shown in \cref{fig:ecal-angular-resolution}).

\textit{$\mu^+\to e^+\gamma\gamma$ channel.} --- The signal spectrum is obtained from $10^7$ $\mu^+\to e^+\gamma\gamma$ decays generated in three-body phase space with \textsc{Geant4} and weighted by the matrix element of \cref{eq:muegg-differential}. The generated energies of the positron and the two photons are folded with the corresponding ECAL responses, and each reconstructed energy is required to exceed 5~MeV. The positron tracking efficiency of 90\% is obtained from simulation. Together with the geometrical acceptance of 70\% and the identification efficiencies of one positron and two photons, it gives a combined efficiency of 56.4\%. The energy selection retains 35.93\%, 48.57\%, and 79.26\% of the signal for $8\,X_0$, $10\,X_0$, and $15\,X_0$, resulting in total signal efficiencies of 20.26\%, 27.38\%, and 44.69\%. The expected background in the analysis window is calculated to be $4.0\times10^{4}$, $9.4\times10^{3}$, and $8.6\times10^{3}$ events per year for the three crystal lengths.

\textit{$\mathrm{M}\to\gamma\gamma$ channel.} --- In the simulation, each signal photon is generated with $E_\gamma=M_{\mathrm{M}}/2=53.08~\mathrm{MeV}$. The total signal efficiency is the product of the geometrical acceptance of 87\%, the muonium formation efficiency of 50\%, the identification efficiency of both photons, and the efficiencies of the energy and angular selections. The energy selection retains 25.67\%, 42.56\%, and 81.83\% of the signal for $8\,X_0$, $10\,X_0$, and $15\,X_0$. The angular selection requires an opening angle within $6.5^\circ$ of $180^\circ$, which optimizes the expected limit, and retains 69.1\% of the signal for the simulated angular resolution. The resulting total signal efficiencies are 6.90\%, 11.44\%, and 22.00\%. Since the formation efficiency is included in the efficiency, the limit applies to the effective branching ratio per muonium, which includes the $1/4$ para-muonium fraction of \cref{eq:mgammagamma}. The number of accidental background events per year is estimated as
\begin{equation}
    N_{\mathrm{bg}}=P_{\mathrm{win}}\,P_{\Omega}\,\epsilon_{\mathrm{geom}}^{\mathrm{M}}\,P_{\mathrm{mis}}\left(1-e^{-R_\mu\Delta t}\right)N_\mu,
    \label{eq:accidental}
\end{equation}
where $N_\mu$ is the number of muons in one year of data taking, $\epsilon_{\mathrm{geom}}^{\mathrm{M}}=87\%$ is the geometrical acceptance, and $1-e^{-R_\mu\Delta t}$ is the probability that another muon decays within $\Delta t=0.6~\mathrm{ns}$ at $R_\mu=10^7~\mathrm{s}^{-1}$. The factor $P_\Omega=(1-\cos6.5^\circ)/2=3.2\times10^{-3}$ is the probability that, for isotropic emission, the second positron lies within a cone of $6.5^\circ$ half-angle around the direction opposite to the first, corresponding to an opening angle within $6.5^\circ$ of $180^\circ$. The effective joint misidentification probability per positron pair, $P_{\mathrm{mis}}=5.3\times10^{-5}$, is obtained from \textsc{Geant4} simulation. The factor $P_{\mathrm{win}}$ is the probability that both positrons exceed 45~MeV after smearing with the positron response and that their sum falls in the analysis window. The accidental background in the analysis window is calculated to be $9.8\times10^{3}$, $8.0\times10^{3}$, and $9.6\times10^{3}$ events per year for the three crystal lengths.

\begin{table}[H]
    \centering
    \caption{Expected 90\% C.L. upper limits on the branching ratios obtained with the binned profile likelihood analysis for various ECAL lengths.}
    \label{tab:branching-ratio-limits}
    \begin{tabular*}{0.9\columnwidth}{
            @{\hspace{8pt}\extracolsep{\fill}}lcc@{\hspace{8pt}}
        }
        \hline
        Channel                                       & \begin{tabular}[c]{@{}c@{}}ECAL \\ length\end{tabular} & \begin{tabular}[c]{@{}c@{}}Upper limit \\ (90\% C.L.)\end{tabular} \\ \hline
        \multirow{3}{*}{$\mu^+\to e^+\gamma\gamma$}   & $8\,X_0$                                               & $1.3\times10^{-12}$                                                 \\
        & $10\,X_0$                                              & $3.3\times10^{-13}$                                                 \\
        & $15\,X_0$                                              & $9.4\times10^{-14}$                                                 \\ \hline
        \multirow{3}{*}{$\mathrm{M}\to\gamma\gamma$} & $8\,X_0$                                               & $3.3\times10^{-12}$                                                 \\
        & $10\,X_0$                                              & $1.7\times10^{-12}$                                                 \\
        & $15\,X_0$                                              & $7.3\times10^{-13}$                                                 \\ \hline
    \end{tabular*}
\end{table}

\textit{Statistical method.} --- For each channel, the expected limit is obtained from the extended binned likelihood
\begin{multline}
    -\ln L(\mu,\boldsymbol{\theta})=\sum_{i=1}^{200}\Biggl[\mu ~p_i+\theta_i b_i-n_i\ln\left(\mu ~p_i+\theta_i b_i\right) \\
        +\frac{(\theta_i-1)^2}{2\sigma_b^2}\Biggr],
    \label{eq:likelihood}
\end{multline}
where $\mu$ is the number of signal events in the analysis window, $p_i$ is the fraction of signal events in bin $i$, $b_i$ is the expected background, $\theta_i$ is the background normalization in bin $i$, and $\sigma_b=0.05$ is the relative width of its Gaussian constraint. The background-only Asimov dataset with $n_i=b_i$ is used~\cite{Cowan:2010js}. The 90\% C.L. limit $\mu_{90}$ is obtained by solving $q_\mu=-2\ln[L(\mu,\hat{\boldsymbol{\theta}}_\mu)/L(0,\mathbf{1})]=1.642$ in the one-sided asymptotic approximation. The limit on the branching ratio is then $\mathcal{B}_{90}=\mu_{90}/(\epsilon_{\mathrm{tot}}N_\mu)$, where $\epsilon_{\mathrm{tot}}$ is the total signal efficiency. The expected limits for the three crystal lengths are listed in \cref{tab:branching-ratio-limits}.